\documentclass[a4paper, 10pt, twocolumn]{article} 
\usepackage[british]{babel}
\usepackage{microtype}
\usepackage{amsmath,amsfonts,amsthm}
\usepackage[svgnames,table]{xcolor}
\definecolor{GammaDarkGreen}{rgb}{0.113,0.278,0.2745}
\definecolor{GammaCharcoal}{rgb}{0.0706, 0.0706, 0.0706}
\definecolor{GammaRed}{HTML}{B71325}
\definecolor{GammaGreen}{HTML}{004846}
\usepackage{booktabs}
\usepackage{lastpage}
\usepackage{graphicx}
\usepackage{enumitem}
\setlist{leftmargin=*,itemsep=0.4ex,parsep=0ex,topsep=0.8ex,partopsep=0ex}
\setlist[itemize]{label=\color{GammaRed}$\triangleright$}
\usepackage{sectsty}
\chapterfont{\normalfont\Large\color{GammaRed}}
\sectionfont{\normalfont\Large\color{GammaRed}}
\subsectionfont{\normalfont\large\color{GammaCharcoal}}
\subsubsectionfont{\normalfont\normalsize\color{GammaGreen}}

\usepackage{subfig}

\usepackage{caption}
\DeclareCaptionLabelFormat{abbrevfig}{\color{GammaRed}Fig.\ #2}
\DeclareCaptionLabelFormat{abbrevtab}{\color{GammaRed}Tab.\ #2}
\usepackage[pdftex]{hyperref}
\pdftrailerid{}
\hypersetup{colorlinks=true,linkcolor=GammaDarkGreen,citecolor=GammaDarkGreen,filecolor=GammaDarkGreen,urlcolor=GammaDarkGreen}

\addto\extrasenglish{%
}

\usepackage{geometry}
\usepackage[utf8]{inputenc}
\usepackage[T1]{fontenc}
\IfFileExists{nimbusmononarrow.sty}{\usepackage{nimbusmononarrow}}{}
\usepackage{tgheros}
\usepackage{sansmath}
\usepackage{fancyhdr}
\usepackage{titling}

\newcommand{\authorstyle}[1]{{\large\color{GammaCharcoal}#1}}
\newcommand{\institution}[1]{{\footnotesize\itshape\color{GammaDarkGreen}#1\/}}

\pretitle{%
    \noindent
    \begin{minipage}[t]{0.63\textwidth}\vspace{20pt}
        \LARGE\color{GammaRed}
}

\posttitle{%
    \end{minipage}%
    \hfill
    \begin{minipage}[t]{0.33\textwidth}\vspace{-50pt}
        \raggedleft
        \includegraphics[width=\linewidth]{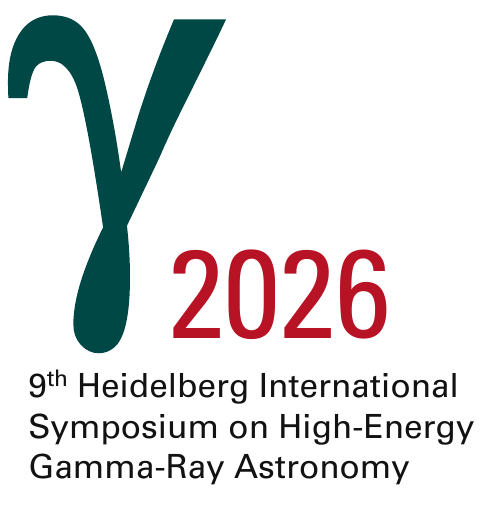}
    \end{minipage}%
}

\preauthor{\color{GammaDarkGreen}}
\postauthor{}
\predate{\begin{flushleft}\large\color{GammaRed}}
\postdate{\par\end{flushleft}}

\usepackage{lettrine}
\usepackage{xstring}
\newcommand{\initial}[1]{\lettrine[lines=2,findent=4pt,nindent=0pt]{\color{GammaRed}\emph{#1}}{}}
\newcommand{\lettrineabstract}[1]{\StrLeft{#1}{1}[\firstletter]\initial{\firstletter}\emph{{\StrGobbleLeft{#1}{1}}}}

\usepackage[backend=bibtex,natbib=true,style=numeric-comp,sorting=none,giveninits=true,citestyle=numeric]{biblatex}
\usepackage[autostyle=true]{csquotes}

\title{
Data-driven improvement of HE to VHE extrapolation schemes of AGN spectra
}

\author{
	\authorstyle{L.~Gréaux\textcolor{GammaDarkGreen}{\textsuperscript{1}}}
	\newline\newline
    {\footnotesize
        \textsuperscript{\color{GammaDarkGreen}1}\institution{Fakultät für Physik \& Astronomie, Ruhr-Universität Bochum, D-44780 Bochum, Germany}
    }\\
}

\date{August 31st, 2026}

\newcommand{\website}{\href{https://plan.events.mpg.de/event/543/}{Proceedings of the 9th Heidelberg Gamma-Ray Symposium}} 

\begin{document}
\sansmath\maketitle
\thispagestyle{fancy}

\lettrineabstract{Over the past three decades, more than seventy blazars have been detected at very high energies (VHE; $E > 0.1$~TeV) by the current generation of imaging atmospheric Cherenkov telescopes (IACTs). Since these instruments require precise pointing for observations, potential new sources must be identified in advance of detection. A common method for this identification is the extrapolation of spectra from sources observed at high energies (HE; $E > 0.1$~GeV) by the Large Area Telescope (LAT) on board the Fermi satellite. However, the assumptions underlying these extrapolation schemes must be carefully evaluated to yield reliable predictions. In this study, we compare different extrapolation schemes used to derive VHE spectra starting from HE observations. We evaluate these schemes using long-term archival IACT observations (from H.E.S.S., MAGIC, VERITAS and older instruments) gathered in STeVECat, the largest collection of VHE extragalactic spectra from IACTs to date. Finally, we identify reliable and robust extrapolation schemes, aimed at improving source identification in the VHE regime.
}

\section{Introduction}

The current generation of imaging atmospheric Cherenkov telescopes (IACTs) has detected more than seventy blazars at very high energies (VHE; $E > 0.1$~TeV), as listed in TeVCat \citep{tevcat}\footnote{\href{https://tevcat2.tevcat.org/}{https://tevcat2.tevcat.org/}}. As IACTs require precise pointing, candidate VHE sources have to be selected before they are detected. Spectra measured at high energies (HE; $E > 0.1$~GeV) by the Large Area Telescope on board \textit{Fermi} \citep{atwood09} provide a natural starting point: extrapolated to VHE, they predict which sources could be detected.

Such extrapolations have been built by assigning different spectral cutoffs according to the source class \citep[e.g.][]{Abdalla_2021}. In the VHE regime, the observed spectra are shaped both by the intrinsic emission of the sources, which may soften or cut off, and by the absorption of $\gamma$ rays on the extragalactic background light (EBL), which increases with energy and redshift. The assumed intrinsic cutoff therefore directly sets the predicted VHE flux, and must be tested against data to yield reliable predictions, as previously done by \citet{NievasRosillo_Hassan_2021}. Such tests are particularly timely with the advent of the Cherenkov Telescope Array Observatory (CTAO)~\citep{2019scta.book.....C}, for which these extrapolations serve as the basis for the simulations of AGN observations used to assess its sensitivity to $\gamma$-ray cosmology and fundamental physics \citep{Abdalla_2021}.

In this work, we address the question: how reliable are common HE to VHE extrapolation schemes? Whereas \citet{NievasRosillo_Hassan_2021} compared extrapolated spectra with the lowest recorded VHE state of each source, we use long-term spectra from the Spectral TeV Extragalactic Catalog \citep[STeVECat;][]{steveCat,STeVECat_Zenodo}, the largest collection of extragalactic VHE spectra from IACTs to date, which we take as representative of the average states of the sources. We systematically test both the cutoff values and their assignment by source class. We present the data and method in Sect.~\ref{sec:method}, compare the extrapolation hypotheses and schemes in Sect.~\ref{sec:results}, and conclude in Sect.~\ref{sec:conclusion}.

\section{Data \& Method}\label{sec:method}

\subsection{VHE spectral corpus}

From STeVECat, we select long-term VHE spectra, with observation periods spanning more than one hundred days, from extragalactic sources with known redshift. This selection amounts to 61 spectra from 33 sources, for a total of 379 VHE flux points. Most of these sources are blazars (28 BL Lac objects and one flat-spectrum radio quasar), but the sample also includes four radio galaxies: M\,87, IC\,310, Centaurus\,A and NGC\,1275. Following the 4LAC-DR3 \citep{4LAC-DR3}, we classify all sources according to the frequency of their synchrotron peak, $\nu_\mathrm{syn}$, as low- (LSPs; $\nu_\mathrm{syn} < 10^{14}$~Hz), intermediate- (ISPs; $10^{14}$~Hz $< \nu_\mathrm{syn} < 10^{15}$~Hz) and high-synchrotron-peaked sources (HSPs; $\nu_\mathrm{syn} > 10^{15}$~Hz). Among HSPs, we further distinguish extreme HSPs (EHSPs), with a synchrotron peak above 1~keV ($\nu_\mathrm{syn} \geq 10^{17.38}$~Hz).

\subsection{Extrapolation hypotheses}

\begin{figure}
    \centering
    \includegraphics[width=\linewidth]{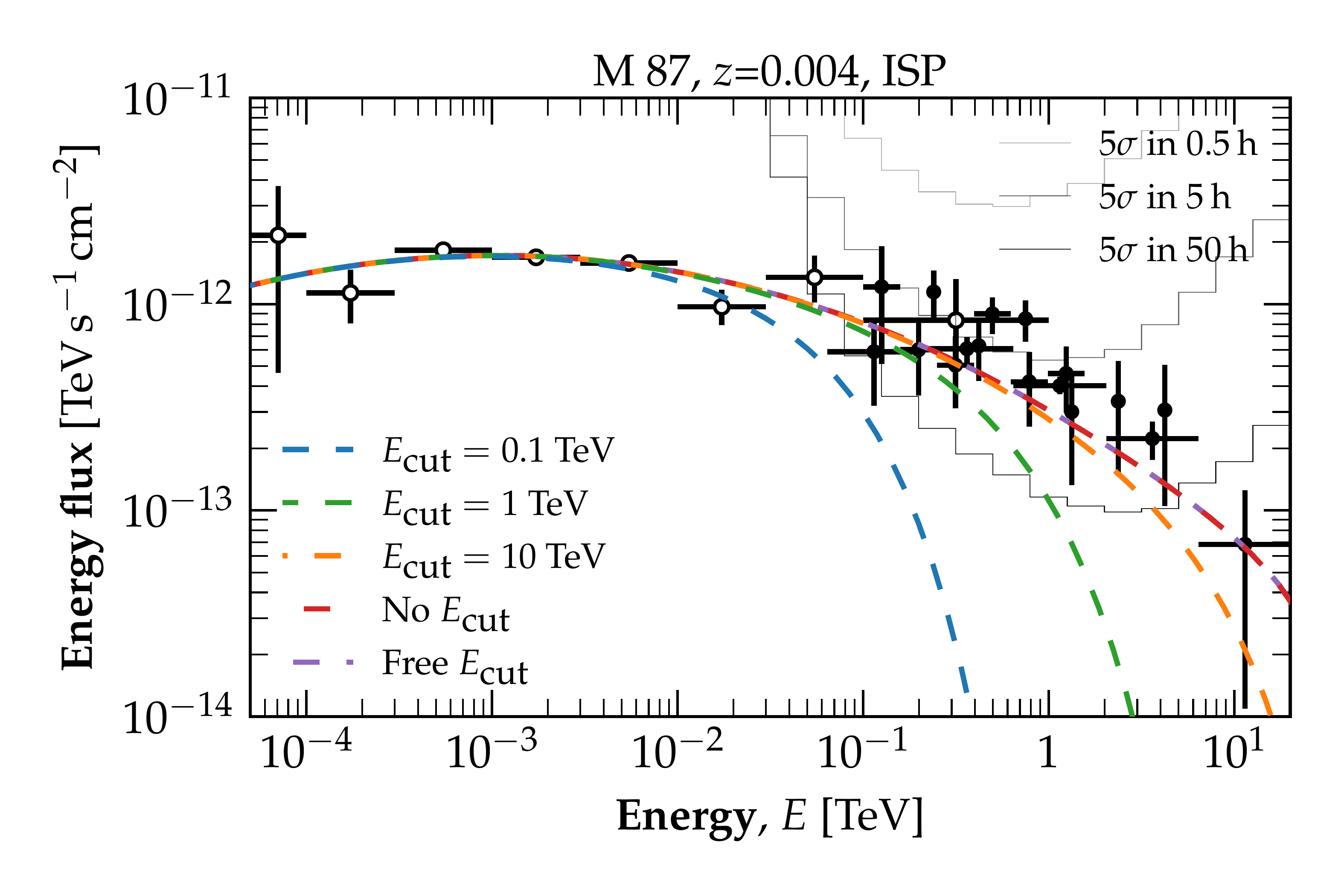}
    \caption{
        Spectrum of M\,87 ($z = 0.004$, ISP). Open and filled points correspond to the HE (4FGL-DR3) and VHE (STeVECat) data, respectively. Dashed lines show the extrapolations obtained for $E_\mathrm{cut} = 0.1$, 1 and 10\,TeV, without cutoff, and with free $E_\mathrm{cut}$. Gray lines show the $5\sigma$ sensitivity of CTAO North in 0.5, 5 and 50\,h \citep{CTAO_IRF_prod5}.
    }
    \label{fig:spectrum}
\end{figure}

For each source, we take as baseline the preferred HE model from the 4FGL-DR3 \citep{4FGL-DR3}, either a pure power law (PL) or a log-parabola (LP). We extend it to VHE by including the attenuation by the EBL expected from the model of \citet{gilmore12}, and a spectral cutoff at energy $E_\mathrm{cut}$ in the rest frame of the source:
\begin{equation}
    \Phi(E) = \Phi_\mathrm{HE}(E)\, e^{-\tau(E, z)}\, e^{-E\,(1+z)/E_\mathrm{cut}},
\end{equation}
where $\Phi_\mathrm{HE}$ is the 4FGL-DR3 model, $\tau$ the EBL optical depth and $z$ the redshift of the source. We choose the EBL model of \citet{gilmore12} based on the results of \citet{2026ApJ..1012..273G}. Using instead the model of \citet{Andrews_2018} changes the mean residuals of each scheme by at most $0.6\sigma$ (Sect.~\ref{sec:results}), and does not impact our conclusions. We study five different hypotheses: a cutoff fixed at $E_\mathrm{cut} = 0.1$, 1 or 10~TeV; no spectral cutoff; or $E_\mathrm{cut}$ left as a free parameter, fitted to the HE data points only, with all other parameters fixed to their 4FGL-DR3 values. Fig.~\ref{fig:spectrum} illustrates these five hypotheses for M\,87.

Following \citet{NievasRosillo_Hassan_2021}, we compare the extrapolated spectra with the observed HE and VHE fluxes using residuals computed in logarithmic scale,
\begin{equation}\label{eq:logres}
    R_i = \frac{\ln\left[\Phi_i/\Phi(E_i)\right]}{\sigma_i^{\ln}},
\end{equation}
where $\Phi_i$ is the measured flux at energy $E_i$, $\Phi(E_i)$ the extrapolated flux, and $\sigma_i^{\ln}$ the uncertainty on $\Phi_i$ in logarithmic scale, so that $R_i$ is expressed in units of the measurement uncertainty. As error bars are asymmetric in logarithmic scale, we use the side facing the model: $\sigma_i^{\ln} = \ln\left[\Phi_i/(\Phi_i-\sigma_i^-)\right]$ if $\Phi(E_i) < \Phi_i$, and $\sigma_i^{\ln} = \ln\left[(\Phi_i+\sigma_i^+)/\Phi_i\right]$ otherwise, where $\sigma_i^-$ and $\sigma_i^+$ are the lower and upper flux uncertainties. For small uncertainties, $\sigma_i^{\ln} \simeq \sigma_i^\pm/\Phi_i$. Points with $\sigma_i^- \geq \Phi_i$, for which $\sigma_i^{\ln}$ is undefined, are discarded. Positive residuals therefore correspond to an underestimation of the observed flux by the extrapolation.

\section{Results}\label{sec:results}

\subsection{Comparison of extrapolation hypotheses}

\begin{figure*}
    \centering
    \includegraphics[width=\linewidth]{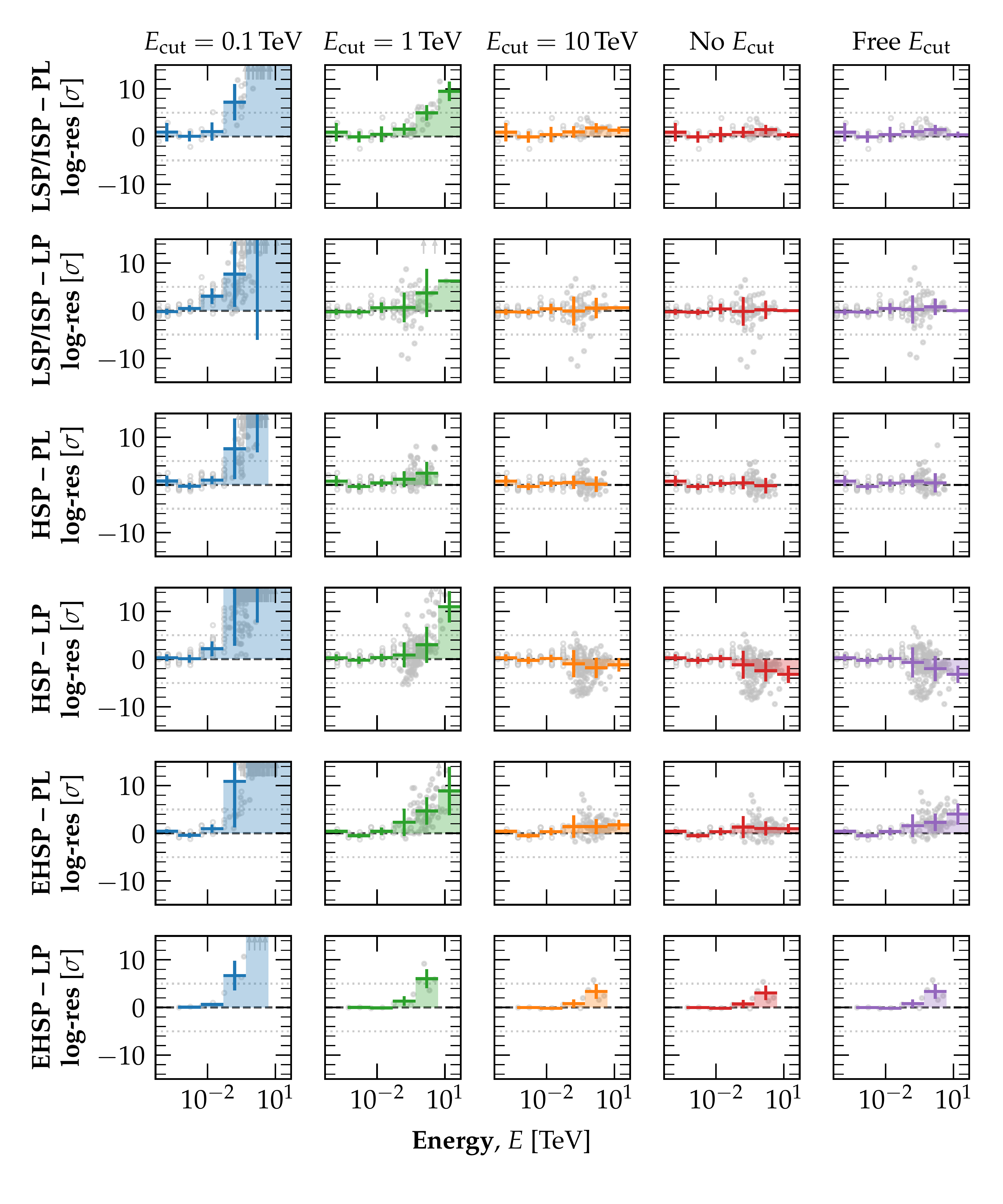}
    \caption{
        Log-scale residuals (Eq.~\ref{eq:logres}) between the extrapolated spectra and the HE and VHE data, separated by type of source and spectral model preferred in the 4FGL-DR3. Each pair of rows corresponds to LSPs and ISPs, HSPs, and EHSPs, respectively. Odd and even rows correspond to sources modeled by power laws and log-parabolae, respectively. The first three columns correspond to spectra obtained by fixing $E_\mathrm{cut}$ to 0.1, 1, and 10\,TeV, respectively. The fourth column corresponds to spectra obtained without adding exponential cutoffs, and the fifth column to spectra fitted with free $E_\mathrm{cut}$.
        Data points from the 4FGL-DR3 and STeVECat are shown in gray. Points above the plotted residual range are represented with upward-pointing arrows. The colored bars and points represent the average of the residuals in the corresponding bins, with error bars corresponding to the standard deviation of the distributions.
    }\label{fig:logres}
\end{figure*}

Overall, the selected VHE spectra show good agreement with the long-term HE spectra: at the lowest VHE energies ($E < 0.3$~TeV), the residuals of the 85 VHE points with respect to the extrapolation without cutoff have a mean of $-0.7\sigma$ and a median of $-0.2\sigma$, small compared to their dispersion of $3.2\sigma$. We therefore consider the VHE spectra to be good representations of the average states of the sources. The log-scale residuals for each hypothesis are shown in Fig.~\ref{fig:logres}, separated by source class and preferred HE model.

We find a consistent behavior for spectra modeled with either a PL or an LP, across the different AGN classes considered. A cutoff at $E_\mathrm{cut} = 0.1$~TeV leads to large positive residuals, i.e.\ a strong underestimation of the VHE flux, and is therefore unrealistic. A cutoff at $E_\mathrm{cut} = 1$~TeV also leads to a systematic underestimation of the observed VHE fluxes, albeit to a lesser extent. Using a 10~TeV cutoff, no cutoff, or a free cutoff parameter leads to residuals distributed around zero, with no clear under- or overestimation of the flux: these three hypotheses show the best agreement with the $\gamma$-ray data. Some class-dependent trends remain between 0.5 and 5~TeV: for the ten HSPs modeled by log-parabolae, the 10~TeV, no-cutoff and free-cutoff hypotheses overestimate the flux, with mean residuals between $-2.5\sigma$ and $-1.8\sigma$, while they slightly underestimate it for the four EHSPs modeled by power laws (between $+1.0\sigma$ and $+2.3\sigma$). These deviations remain small compared to those obtained with cutoffs at or below 1~TeV.

\subsection{Comparison of extrapolation schemes}

\begin{figure}
    \centering
    \includegraphics[width=\linewidth]{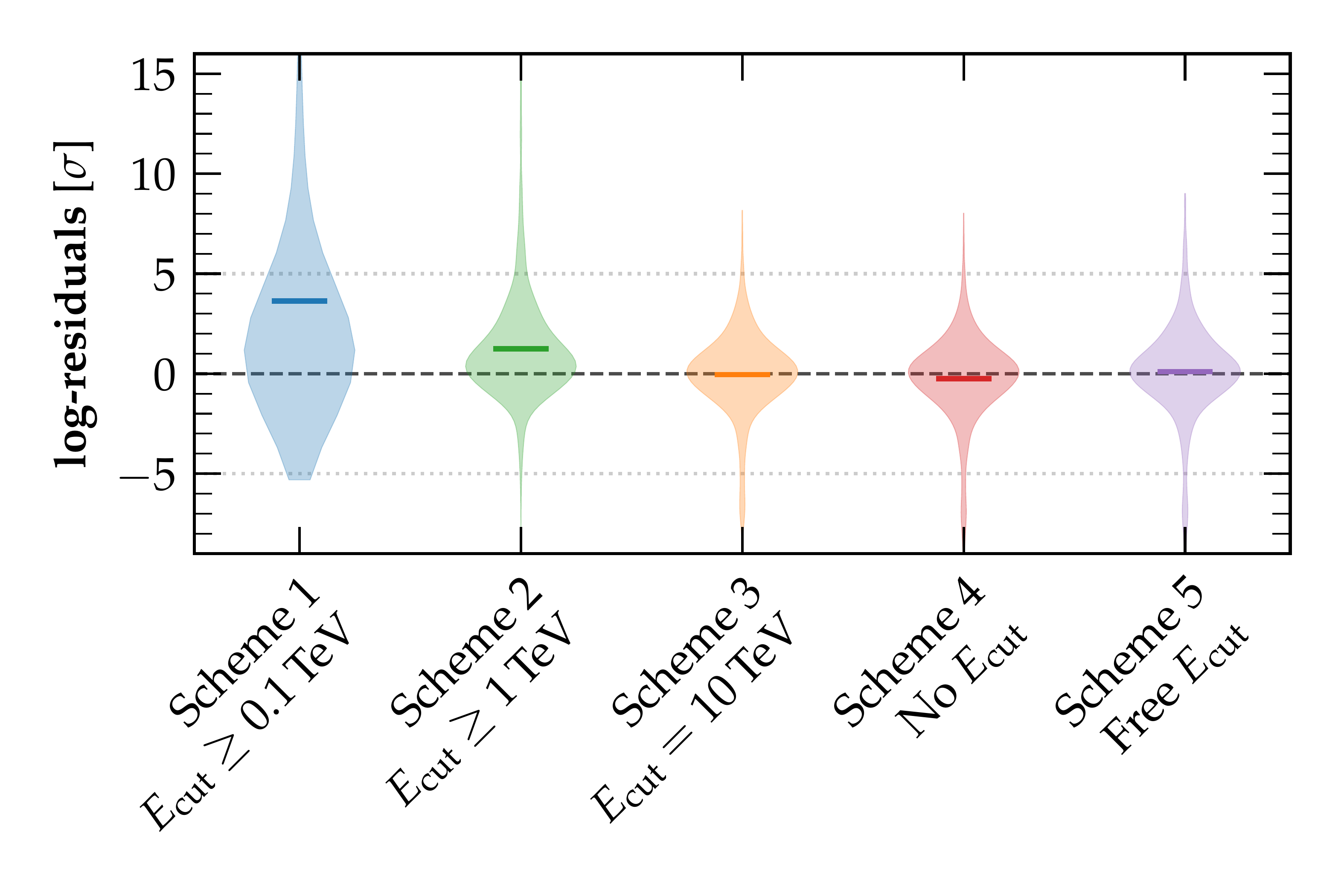}
    \caption{
        Distributions of the log-scale residuals for the five extrapolation schemes, combining all HE and VHE data points, for sources modeled by both power laws and log-parabolae in the 4FGL-DR3. Scheme 1 (blue) uses $E_\mathrm{cut} = 0.1$\,TeV for ISPs and LSPs, 1\,TeV for HSPs and 10\,TeV for EHSPs. Scheme 2 (green) uses 1\,TeV for ISPs, LSPs and HSPs, and 10\,TeV for EHSPs. Scheme 3 (orange) uses 10\,TeV for all sources. Scheme 4 (red) uses no energy cutoff, and scheme 5 (purple) leaves $E_\mathrm{cut}$ as a free parameter. Horizontal bars mark the mean of each distribution.
    }\label{fig:schemes}
\end{figure}

Previous works assigned different values of $E_\mathrm{cut}$ according to source class \citep{Abdalla_2021}. Given the results shown in Fig.~\ref{fig:logres}, we compare this approach (scheme 1) with four additional schemes:
\begin{itemize}
    \item Scheme 1: $E_\mathrm{cut} = 0.1$~TeV for LSPs/ISPs, $E_\mathrm{cut} = 1$~TeV for HSPs, $E_\mathrm{cut} = 10$~TeV for EHSPs;
    \item Scheme 2: $E_\mathrm{cut} = 1$~TeV for LSPs/ISPs/HSPs, $E_\mathrm{cut} = 10$~TeV for EHSPs;
    \item Scheme 3: $E_\mathrm{cut} = 10$~TeV for all sources;
    \item Scheme 4: no spectral cutoff;
    \item Scheme 5: $E_\mathrm{cut}$ as a free parameter for all sources.
\end{itemize}
We show in Fig.~\ref{fig:schemes} the log-scale residuals for these five extrapolation schemes, combined across all HE and VHE data points. Consistently with Fig.~\ref{fig:logres}, schemes 1 and 2, which require spectral cutoffs at 0.1 or 1~TeV, lead to an overall underestimation of the spectral flux, while the three other schemes produce fluxes compatible with the data. Restricting to the 372 VHE points for which $R_i$ is defined, the mean residuals and standard deviations are $6.1 \pm 15.1$, $2.1 \pm 3.5$, $-0.3 \pm 2.8$, $-0.6 \pm 2.8$ and $0.0 \pm 3.1$ (in units of $\sigma$) for schemes 1 to 5, respectively. Using the EBL model of \citet{Andrews_2018} instead, these values become $6.6 \pm 15.0$, $2.6 \pm 3.5$, $0.3 \pm 2.7$, $-0.1 \pm 2.7$ and $0.3 \pm 2.8$: the shifts remain small compared to the dispersions, and the conclusions above are unchanged. Although scheme 5 performs similarly to schemes 3 and 4 on this sample, it requires fitting an additional free parameter for each source, constrained by the HE data alone, which may make the extrapolation less stable in general, e.g.\ for sources with limited HE statistics. We therefore favor the simpler schemes 3 and 4.

\section{Conclusion}\label{sec:conclusion}

We performed a data-driven assessment of HE to VHE extrapolation schemes for AGN spectra, using 61 long-term VHE spectra from STeVECat, the largest catalog of VHE spectra from IACTs to date. We find that spectral cutoffs at or below 1~TeV are unrealistic: in particular, the class-based scheme used in previous works underestimates the observed VHE fluxes by about $6\sigma$ on average. Including the attenuation induced by the EBL seems sufficient to describe the flux suppression observed at the highest energies, and this result holds for both EBL models tested. We therefore propose, as a reliable HE to VHE extrapolation scheme, to use either a cutoff at $E_\mathrm{cut} = 10$~TeV or no spectral cutoff for all sources.

\section*{Acknowledgements}

This work made use of Gammapy \citep{gammapy}, a community-developed Python package for $\gamma$-ray astronomy. This research has made use of the CTA instrument response functions provided by the CTA Consortium and Observatory, see \url{https://www.ctao-observatory.org/science/cta-performance/} (version prod5 v0.1; \citealp{CTAO_IRF_prod5}) for more details.

\printbibliography[title={References}]

@INPROCEEDINGS{steveCat,
       author = {{Gr{\'e}aux}, L. and {Biteau}, J. and {Hassan}, T. and {Hervet}, O. and {Nievas Rosillo}, M. and {Williams}, D.~A.},
        title = "{STeVECat, the Spectral TeV Extragalactic Catalog}",
    booktitle = {38th International Cosmic Ray Conference (ICRC2023)},
       series = {PoS},
       volume = {444},
         year = 2023,
        pages = {751},
          doi = {10.22323/1.444.0751},
       adsurl = {https://ui.adsabs.harvard.edu/abs/2024icrc.confE.751G}
}

@MISC{STeVECat_Zenodo,
       author = {{Gr{\'e}aux}, L. and {Biteau}, J. and {Hassan}, T. and {Hervet}, O. and {Nievas Rosillo}, M. and {Williams}, D.~A.},
        title = "{STeVECat, the Spectral TeV Extragalactic Catalog}",
 howpublished = {Zenodo},
      version = {1},
        month = jul,
         year = 2023,
          doi = {10.5281/zenodo.8152245}
}

@article{NievasRosillo_Hassan_2021,
  author = "Nievas Rosillo, Mireia  and  Hassan, Tarek",
  title = "{A data-driven evaluation of Fermi-LAT extrapolation schemes to the VHE regime.}",
  doi = "10.22323/1.395.0722",
  journal = "PoS",
  year = 2021,
  volume = "ICRC2021",
  pages = "722"
}

@ARTICLE{Abdalla_2021,
       author = {{Abdalla}, H. and {Abe}, H. and {Acero}, F. and {Acharyya}, A. and {Adam}, R. and {Agudo}, I. and {Aguirre-Santaella}, A. and {Alfaro}, R. and {Alfaro}, J. and {Alispach}, C. and {Aloisio}, R. and {Alves Batista}, R. and {Amati}, L. and {Amato}, E. and {Ambrosi}, G. and {Ang{\"u}ner}, E.~O. and {Araudo}, A. and {Armstrong}, T. and {Arqueros}, F. and {Arrabito}, L. and {Asano}, K. and {Ascas{\'\i}bar}, Y. and {Ashley}, M. and {Backes}, M. and {Balazs}, C. and {Balbo}, M. and {Balmaverde}, B. and {Baquero Larriva}, A. and {Barbosa Martins}, V. and {Barkov}, M. and {Baroncelli}, L. and {Barres de Almeida}, U. and {Barrio}, J.~A. and {Batista}, P. -I. and {Becerra Gonz{\'a}lez}, J. and {Becherini}, Y. and {Beck}, G. and {Becker Tjus}, J. and {Belmont}, R. and {Benbow}, W. and {Bernardini}, E. and {Berti}, A. and {Berton}, M. and {Bertucci}, B. and {Beshley}, V. and {Bi}, B. and {Biasuzzi}, B. and {Biland}, A. and {Bissaldi}, E. and {Biteau}, J. and {Blanch}, O. and {Bocchino}, F. and {Boisson}, C. and {Bolmont}, J. and {Bonanno}, G. and {Bonneau Arbeletche}, L. and {Bonnoli}, G. and {Bordas}, P. and {Bottacini}, E. and {B{\"o}ttcher}, M. and {Bozhilov}, V. and {Bregeon}, J. and {Brill}, A. and {Brown}, A.~M. and {Bruno}, P. and {Bruno}, A. and {Bulgarelli}, A. and {Burton}, M. and {Buscemi}, M. and {Caccianiga}, A. and {Cameron}, R. and {Capasso}, M. and {Caprai}, M. and {Caproni}, A. and {Capuzzo-Dolcetta}, R. and {Caraveo}, P. and {Carosi}, R. and {Carosi}, A. and {Casanova}, S. and {Cascone}, E. and {Cauz}, D. and {Cerny}, K. and {Cerruti}, M. and {Chadwick}, P. and {Chaty}, S. and {Chen}, A. and {Chernyakova}, M. and {Chiaro}, G. and {Chiavassa}, A. and {Chytka}, L. and {Conforti}, V. and {Conte}, F. and {Contreras}, J.~L. and {Coronado-Blazquez}, J. and {Cortina}, J. and {Costa}, A. and {Costantini}, H. and {Covino}, S. and {Cristofari}, P. and {Cuevas}, O. and {D'Ammando}, F. and {Daniel}, M.~K. and {Davies}, J. and {Dazzi}, F. and {De Angelis}, A. and {de Bony de Lavergne}, M. and {De Caprio}, V. and {de C{\'a}ssia dos Anjos}, R. and {de Gouveia Dal Pino}, E.~M. and {De Lotto}, B. and {De Martino}, D. and {de Naurois}, M. and {de O{\~n}a Wilhelmi}, E. and {De Palma}, F. and {de Souza}, V. and {Delgado}, C. and {Della Ceca}, R. and {della Volpe}, D. and {Depaoli}, D. and {Di Girolamo}, T. and {Di Pierro}, F. and {D{\'\i}az}, C. and {D{\'\i}az-Bahamondes}, C. and {Diebold}, S. and {Djannati-Ata{\"\i}}, A. and {Dmytriiev}, A. and {Dom{\'\i}nguez}, A. and {Donini}, A. and {Dorner}, D. and {Doro}, M. and {Dournaux}, J. and {Dwarkadas}, V.~V. and {Ebr}, J. and {Eckner}, C. and {Einecke}, S. and {Ekoume}, T.~R.~N. and {Els{\"a}sser}, D. and {Emery}, G. and {Evoli}, C. and {Fairbairn}, M. and {Falceta-Goncalves}, D. and {Fegan}, S. and {Feng}, Q. and {Ferrand}, G. and {Fiandrini}, E. and {Fiasson}, A. and {Fioretti}, V. and {Foffano}, L. and {Fonseca}, M.~V. and {Font}, L. and {Fontaine}, G. and {Franco}, F.~J. and {Freixas Coromina}, L. and {Fukami}, S. and {Fukazawa}, Y. and {Fukui}, Y. and {Gaggero}, D. and {Galanti}, G. and {Gammaldi}, V. and {Garcia}, E. and {Garczarczyk}, M. and {Gascon}, D. and {Gaug}, M. and {Gent}, A. and {Ghalumyan}, A. and {Ghirlanda}, G. and {Gianotti}, F. and {Giarrusso}, M. and {Giavitto}, G. and {Giglietto}, N. and {Giordano}, F. and {Glicenstein}, J. and {Goldoni}, P. and {Gonz{\'a}lez}, J.~M. and {Gourgouliatos}, K. and {Grabarczyk}, T. and {Grandi}, P. and {Granot}, J. and {Grasso}, D. and {Green}, J. and {Grube}, J. and {Gueta}, O. and {Gunji}, S. and {Halim}, A. and {Harvey}, M. and {Hassan Collado}, T. and {Hayashi}, K. and {Heller}, M. and {Hern{\'a}ndez Cadena}, S. and {Hervet}, O. and {Hinton}, J. and {Hiroshima}, N. and {Hnatyk}, B. and {Hnatyk}, R. and {Hoffmann}, D. and {Hofmann}, W. and {Holder}, J. and {Horan}, D. and {H{\"o}randel}, J. and {Horvath}, P.},
        title = "{Sensitivity of the Cherenkov Telescope Array for probing cosmology and fundamental physics with gamma-ray propagation}",
      journal = {\jcap},
         year = 2021,
        month = feb,
       volume = {2021},
       number = {2},
          eid = {048},
        pages = {048},
          doi = {10.1088/1475-7516/2021/02/048},
archivePrefix = {arXiv},
       eprint = {2010.01349},
 primaryClass = {astro-ph.HE},
       adsurl = {https://ui.adsabs.harvard.edu/abs/2021JCAP...02..048A}
}

@ARTICLE{4FGL-DR3,
       author = {{Abdollahi}, S. and {Acero}, F. and {Baldini}, L. and others},
        title = "{Incremental Fermi Large Area Telescope Fourth Source Catalog}",
      journal = {ApJS},
         year = 2022,
       volume = {260},
       number = {2},
        pages = {53},
          doi = {10.3847/1538-4365/ac6751}
}

@ARTICLE{4LAC-DR3,
       author = {{Ajello}, M. and {Baldini}, L. and {Ballet}, J. and others},
        title = "{The Fourth Catalog of Active Galactic Nuclei Detected by the Fermi Large Area Telescope: Data Release 3}",
      journal = {ApJS},
         year = 2022,
       volume = {263},
       number = {2},
        pages = {24},
          doi = {10.3847/1538-4365/ac9523},
       eprint = {2209.12070},
archivePrefix = {arXiv},
 primaryClass = {astro-ph.HE}
}

@BOOK{2019scta.book.....C,
       author = {{Cherenkov Telescope Array Consortium} and {Acharya}, B.~S. and {Agudo}, I. and {Al Samarai}, I. and {Alfaro}, R. and {Alfaro}, J. and {Alispach}, C. and {Alves Batista}, R. and {Amans}, J.-P. and {Amato}, E. and et al.},
        title = "{Science with the Cherenkov Telescope Array}",
         year = 2019,
          doi = {10.1142/10986},
       adsurl = {https://scixplorer.org/abs/2019scta.book.....C}
}

@MISC{CTAO_IRF_prod5,
       author = {{Cherenkov Telescope Array Observatory} and {Cherenkov Telescope Array Consortium}},
        title = "{CTAO Instrument Response Functions -- prod5 version v0.1}",
    publisher = {Zenodo},
         year = 2021,
      version = {v0.1},
          doi = {10.5281/zenodo.5499840}
}

@ARTICLE{gilmore12,
       author = {{Gilmore}, R. C. and {Somerville}, R. S. and {Primack}, J. R. and {Dom{\'\i}nguez}, A.},
        title = "{Semi-analytic modelling of the extragalactic background light and consequences for extragalactic gamma-ray spectra}",
      journal = {\mnras},
         year = 2012,
       volume = {422},
        pages = {3189--3207},
          doi = {10.1111/j.1365-2966.2012.20841.x},
       eprint = {1104.0671},
archivePrefix = {arXiv},
 primaryClass = {astro-ph.CO}
}

@ARTICLE{gammapy,
       author = {{Donath}, A. and {Terrier}, R. and {Remy}, Q. and others},
        title = "{Gammapy: A Python package for gamma-ray astronomy}",
      journal = {A\&A},
         year = 2023,
       volume = {678},
        pages = {A157},
          doi = {10.1051/0004-6361/202346488},
       eprint = {2308.13584},
archivePrefix = {arXiv},
 primaryClass = {astro-ph.IM}
}

@INPROCEEDINGS{tevcat,
       author = {{Wakely}, S. P. and {Horan}, D.},
        title = "{TeVCat: An online catalog for Very High Energy Gamma-Ray Astronomy}",
    booktitle = {International Cosmic Ray Conference},
         year = 2008,
       volume = {3},
        pages = {1341--1344}
}

@ARTICLE{atwood09,
       author = {{Atwood}, W. B. and {Abdo}, A. A. and {Ackermann}, M. and others},
        title = "{The Large Area Telescope on the Fermi Gamma-Ray Space Telescope Mission}",
      journal = {ApJ},
         year = 2009,
       volume = {697},
       number = {2},
        pages = {1071--1102},
          doi = {10.1088/0004-637X/697/2/1071}
}

@ARTICLE{Andrews_2018,
       author = {{Andrews}, S.~K. and {Driver}, S.~P. and {Davies}, L.~J.~M. and {Lagos}, C. d. P. and {Robotham}, A.~S.~G.},
        title = "{Modelling the cosmic spectral energy distribution and extragalactic background light over all time}",
      journal = {\mnras},
         year = 2018,
        month = feb,
       volume = {474},
       number = {1},
        pages = {898-916},
          doi = {10.1093/mnras/stx2843},
archivePrefix = {arXiv},
       eprint = {1710.11329},
 primaryClass = {astro-ph.GA},
       adsurl = {https://ui.adsabs.harvard.edu/abs/2018MNRAS.474..898A}
}

@ARTICLE{2026ApJ..1012..273G,
       author = {{Gr{\'e}aux}, Lucas and {Condorelli}, Antonio and {Morejon}, Leonel and {Kampert}, Karl-Heinz and {Biteau}, Jonathan},
        title = "{Impact of Uncertainties on the Cosmic Optical and Infrared Backgrounds on the Propagation of Astroparticles}",
      journal = {\apj},
         year = 2026,
        month = dec,
       volume = {1012},
       number = {2},
          eid = {273},
          doi = {10.3847/1538-4357/aeb264},
archivePrefix = {arXiv},
       eprint = {2609.15896},
 primaryClass = {astro-ph.HE},
       adsurl = {https://scixplorer.org/abs/2026ApJ..1012..273G}
}

\end{document}